\documentclass[twocolumn]{aastex701}
\usepackage{bm}
\usepackage{tablefootnote}  % 添加这个宏包

\usepackage{algorithm}
\usepackage{graphicx}
\usepackage{tikz}
\usepackage{xspace}
\usepackage{amsmath,amssymb,amsxtra,amsfonts}
\usetikzlibrary{
    shapes.geometric,
    arrows.meta,
    positioning,
    calc
} % 后文中已有，迁移到此
\newsavebox{\catalogtablebox}

\providecommand{\apjs}{ApJS}
\providecommand{\apjl}{ApJL}

\providecommand{\aap}{A\&A}

\newcommand{\oiii}{\hbox{[O\,{\scriptsize III}]}}

\newcommand{\Ha}{\textrm{H}\ensuremath{\alpha}\xspace}
\newcommand{\Hb}{\textrm{H}\ensuremath{\beta}\xspace}
\newcommand{\Hg}{\textrm{H}\ensuremath{\gamma}\xspace}

\newcommand{\OII}{[\textrm{O}~\textsc{ii}]\xspace}
\newcommand{\OIII}{[\textrm{O}~\textsc{iii}]\xspace}

\newcommand{\NeIII}{[\textrm{Ne}~\textsc{iii}]\xspace}

\hypersetup{
  colorlinks=true,
  linkcolor=blue,
  citecolor=blue,
  urlcolor=blue,
  pdfborder={0 0 0}
}

\usepackage{xcolor}

\begin{document}
% \ensubject{astrophysics}

%%%%%%%%%%%%%%%%%%%%%%%%%%%%%%%%%%%%%%%%%%%%%%%%%%%%%%%
%%% Article type and metadata
%%%%%%%%%%%%%%%%%%%%%%%%%%%%%%%%%%%%%%%%%%%%%%%%%%%%%%%
% \ArticleType{Article}
% \SpecialTopic{SPECIAL TOPIC: }
% \Year{2026}
% \Month{January}
% \Vol{69}
% \No{1}
% \DOI{??}
% \ArtNo{000000}
% \ReceiveDate{January 11, 2023}
% \AcceptDate{April 6, 2023}

%%% Title
\title{Spatially resolved metallicities in galaxies during the epoch of reionization from JWST NIRSpec/MSA prism spectroscopy}

%%% Authors and corresponding emails
%% lead authors
%\author[ORCID]{NAME}
%\affil{}
%\email{}

% \correspondingauthor{} % AASTeX v7 官方指南要求只使用一个通讯，代表同行评审期间的主要联系人
\correspondingauthor{Hang Zhou, Xin Wang}
\email{zhouhang23@mails.ucas.ac.cn \quad xwang@ucas.ac.cn}

\author[0009-0004-7133-9375]{Hang Zhou}
\altaffiliation{Equally contributed to this work.}
\affiliation{School of Astronomy and Space Science, University of Chinese Academy of Sciences (UCAS), Beijing 100049, China}
\email[]{}
% \email{zhouhang23@mails.ucas.ac.cn}

\author[0009-0000-2569-2742]{Weiwen Kong}
\altaffiliation{Equally contributed to this work.}
\affiliation{School of Mechanics and Photoelectric Physics, Anhui University of Science and Technology, Huainan 232001, People's Republic of China}
\email[]{}
% \email{weiwenkong@aust.edu.cn}

\author[0000-0002-9373-3865]{Xin Wang}
\affiliation{School of Astronomy and Space Science, University of Chinese Academy of Sciences (UCAS), Beijing 100049, China}
\affiliation{National Astronomical Observatories, Chinese Academy of Sciences, Beijing 100101, China}
\affiliation{Institute for Frontiers in Astronomy and Astrophysics, Beijing Normal University,  Beijing 102206, China}
\email[]{}
% \email{xwang@ucas.ac.cn}

\author[0000-0002-6386-7299]{Raymond C.\ Simons}
\affiliation{Department of Engineering and Physics, Providence College, 1 Cunningham Sq, Providence, RI 02918 USA}
\email[]{}

\author[0000-0002-3254-9044]{Karl Glazebrook}
\affiliation{Centre for Astrophysics and Supercomputing, Swinburne University of Technology, PO Box 218, Hawthorn, VIC 3122, Australia}
\email[]{}

\author[0000-0003-2804-0648]{Themiya Nanayakkara}
\affiliation{Sydney Institute for Astronomy, School of Physics, The University of Sydney, Sydney, NSW 2006, Australia}
\email[]{}

\author[0000-0002-2057-5376]{Ivo Labbé}
\affiliation{Centre for Astrophysics and Supercomputing, Swinburne University of Technology, PO Box 218, Hawthorn, VIC 3122, Australia}
\email[]{}

\author[0009-0005-3823-9302]{Yuxuan Pang}
\affiliation{School of Astronomy and Space Science, University of Chinese Academy of Sciences (UCAS), Beijing 100049, China}
\email[]{}

\author[0009-0005-8170-5153]{Xunda Sun}
\affil{School of Astronomy and Space Science, University of Chinese Academy of Sciences (UCAS), Beijing 100049, China}
\email[]{}

\author[0009-0007-6655-366X]{Shengzhe Wang}
\affiliation{National Astronomical Observatories, Chinese Academy of Sciences, Beijing 100101, China}
\affiliation{School of Astronomy and Space Science, University of Chinese Academy of Sciences (UCAS), Beijing 100049, China}
\email[]{}

\author[0000-0002-0663-814X]{Yiming Yang}
\affil{National Astronomical Observatories, Chinese Academy of Sciences, Beijing 100101, China}
\affil{School of Astronomy and Space Science, University of Chinese Academy of Sciences (UCAS), Beijing 100049, China}
\email[]{}

\author[0009-0007-7542-1140]{Chunyi Zhang}
\affil{School of Astronomy and Space Science, University of Chinese Academy of Sciences (UCAS), Beijing 100049, China}
\email[]{}

\author[0009-0006-1255-9567]{Qianqiao Zhou}
\affiliation{School of Astronomy and Space Science, University of Chinese Academy of Sciences (UCAS), Beijing 100049, China}
\email[]{}

%%% Abstract
\begin{abstract}
The baryon cycle has been extensively investigated as a key driver of galaxy evolution, and the gas-phase metallicity gradient serves as a sensitive probe of the underlying processes shaping galaxy formation and assembly. In this work, we exploit JWST NIRSpec micro-shutter assembly (MSA) PRISM observations from the UNCOVER survey (GO-2561) in the Abell~2744 field, which deliver continuous spectral coverage from $0.7$ to $5.3~\mu{\rm m}$ and capture the full suite of rest frame optical emission line diagnostics for galaxies at high redshift. From this parent sample, we select five galaxies at $z>7.5$ and perform per-pixel spectral extraction along the MSA slitlets to derive spatially resolved gas-phase metallicity gradients at the pixel level. We further assess the impact of instrumental effects on the recovered metallicity gradients through forward simulations, finding that the resulting offsets follow an approximately Gaussian distribution, with standard deviations ranging from $0.050\,\mathrm{dex/kpc}$ to $0.056\,\mathrm{dex/kpc}$ across the redshift range considered.  We find no clear correlation between the gas-phase metallicity gradient and stellar mass with linear fits yielding only weak slopes. Our methodology demonstrates a viable pathway for efficiently performing spatially resolved analyses of large galaxy samples in the early Universe, and can be readily applied across the NIRSpec/MSA archive.
\end{abstract}

%%% Keywords
\keywords{Metallicity (1031); Chemical abundances (224); High-redshift galaxies (734); Galaxy evolution (594); Galaxy structure (622)}
% \keywords{keyword 1, keyword 2, keyword 3} % ApJ已经采用UAT主题概念，正式投稿时选择相应主题

\section{Introduction}
\label{sec:intro}

Galaxy formation and chemical evolution have been extensively studied over the past decades \citep{Tinsley1968, Matteucci2012}. In the prevailing picture of the baryon cycle, gas in the circumgalactic medium (CGM) accretes onto galaxies and replenishes the interstellar medium (ISM), thereby fueling subsequent star formation, while feedback-driven outflows return metal enriched material back to the CGM \citep{Peroux2020, Tumlinson2017}. Mapping the spatial distribution of gas-phase metallicity offers a powerful diagnostic of these processes, as it encodes the cumulative history of gas accretion, star formation, and feedback within galaxies. In particular, the radial metallicity gradient provides a compact and physically motivated parameterization of this distribution, and has long been regarded as a key observational tracer of galaxy assembly and chemical enrichment.

Observed metallicity gradients exhibit three distinct regimes including negative, flat and positive metallicity gradients, while each carry complementary information about the underlying assembly history. Negative gradients, in which metallicity decreases with galaxy radius, are the most commonly observed configuration in the local Universe and are naturally explained within the framework of the inside-out disk formation scenario \citep{Chiosi1980, Boissier1999}, whereby the inner regions assemble earlier and undergo more extensive chemical enrichment than the outskirts. This prediction is supported by a large body of observations of nearby galaxies \citep{Searle1971, Henry2010, Luck2011, Ho2015, Frankel2019}. More recently, similarly negative gradients have been reported in a subset of high redshift galaxies, consistent with inside-out enrichment already being established at early cosmic epochs \citep{Ju2025, Li2025}.

Flat and even positive metallicity gradients have also been reported in galaxies at both low and high redshift \citep{Wang2017,Koller2026,carton2018}. Such gradients are commonly attributed to processes that efficiently redistribute or dilute metals across the galactic disk, including outflows driven by feedback \citep{Belfiore2017}, gas-rich mergers and tidal interactions \citep{Kewley2010, Rupke2010}, and the accretion of gas with low metallicity from CGM \citep{Cresci2010, Almeida2014}.

Several theoretical models have been proposed to explain the origin of metallicity gradients, including those addressing their formation \citep{lian2018, Lian_2017, Schonrich2017}. Negative metallicity gradients are predicted by a number of models \citep{Samland1997, Molla2019, Hemler2021, Gibson2013}. Other simulations produce relatively flat gradients under certain physical conditions \citep{Tissera2022}.

Numerical simulations provide a powerful framework based on first principles for investigating galaxy formation and chemical evolution. On one hand, semi-analytic models (SAMs) coupled with N-body simulations and multi-ring galactic chemical evolution (GCE) prescriptions have been widely employed to interpret observed metallicity gradients \citep{Fu2013, Yates2021}. On the other hand, modern hydrodynamical simulations, such as EAGLE \citep{EAGLE}, FIRE-2 \citep{FIRE}, FOGGIE \citep{, acharyya2025Astrophys.J.FiguringOutGas}, and IllustrisTNG \citep{TNG} enabling direct theoretical predictions of the spatial distribution of metals and its evolution across cosmic time. Together, these complementary approaches offer valuable insights into how galaxies assemble their metal content through the interplay of gas accretion, in situ star formation, and feedback-driven redistribution.

A substantial body of work has measured spatially resolved metallicity gradients using slitless spectroscopy and integral field unit (IFU) observations. In these approaches, the spatially resolved data cubes permit Voronoi binning \citep{Koller2026,venturi_gas-phase_2024}, which groups neighbouring spaxels into contiguous regions of comparable signal-to-noise (SNR) that can then be treated as independent spatial elements for gradient measurements. In this work, we extract one spectrum per spatial row along the slitlet (i.e., in the cross-dispersion direction), preserving the spatial information needed to measure metallicity gradients. We apply this method to five galaxies at $z>7.5$ to investigate the enrichment and redistribution of metals during the epoch of reionization.

Throughout this work, we adopt a flat $\Lambda$CDM cosmology with $H_0 = 70~\mathrm{km~s^{-1}~Mpc^{-1}}$, $\Omega_{\rm m} = 0.3$, and $\Omega_{\Lambda} = 0.7$.

\section{Observations} 

This work utilizes data from the JWST Treasury Program GO-2561 (UNCOVER; PI: I.~Labb\'{e}) \citep{Bezanson2024}, which provides deep observations of the lensing cluster Abell 2744 including  NIRCam imaging and NIRSpec/PRISM multi-object spectroscopy (MOS). The NIRCam imaging spans short and long wavelength bands (F090W, F115W, F150W, F200W, F444W, among others; \citealp{Suess2024}), while the NIRSpec/PRISM data \citep{Price2025} provide low resolution spectra ($R\sim100$) covering 0.7--5.3\,$\mu$m.

\begin{table*}[htbp]
\centering
\caption{Summary of the galaxy sample and derived physical properties. }
\label{table:catalog}
\setlength{\tabcolsep}{6pt}
\renewcommand{\arraystretch}{1.15}
\sbox{\catalogtablebox}{%
\(\begin{tabular}{@{}lccccccc@{}}
\hline\hline

% 中间的表头和数据保持不变

\noalign{\vskip 2pt}
ID & Redshift & RA & DEC & $\log(M_\star/\mathrm{M}_\odot)$ & $\log(\mathrm{SFR})$ & $\nabla \log(\mathrm{O/H})$ & $R_{e}$ \\
   &          & (J2000.0) & (J2000.0) & & ($\mathrm{M}_\odot/\mathrm{yr}$) & (dex\,kpc$^{-1}$) & (arcsec)  \\
\noalign{\vskip 2pt}
\hline
\noalign{\vskip 3pt}
Abell2744-3686  & 9.311 & 3.617202 & $-30.425534$ & $9.20^{+0.10}_{-0.20}$ & $\phantom{-}0.97 \pm 0.08$ & $\phantom{-}0.00 \pm 0.06$  &  0.143 \\
Abell2744-10646 & 8.510 & 3.636960 & $-30.406362$ & $9.57^{+0.01}_{-0.01}$ & $\phantom{-}2.09 \pm 0.01$ & $-0.10 \pm 0.07$ & 0.082 \\
Abell2744-24531 & 7.891 & 3.601343 & $-30.379199$ & $7.85^{+0.13}_{-0.07}$ & $\phantom{-}1.71 \pm 0.02$ & $\phantom{-}0.12 \pm 0.19$ &  0.035 \\
Abell2744-60157 & 7.881 & 3.603847 & $-30.382238$ & $9.15^{+0.21}_{-0.12}$ & $\phantom{-}0.21 \pm 0.13$ & $\phantom{-}0.38 \pm 0.21$ & 0.107 \\
Abell2744-8259  & 7.615 & 3.580105 & $-30.437625$ & $8.57^{+0.23}_{-0.07}$ & $\phantom{-}0.81 \pm 0.02$ & $-0.04 \pm 0.07$ & 0.062 \\
\noalign{\vskip 2pt}
\hline
\end{tabular}\)%
}
\centerline{\usebox{\catalogtablebox}}

\par\vspace{3pt}

\centerline{%
    \parbox[t]{\wd\catalogtablebox}{%
        \footnotesize
        \raggedright
        \textit{Note.}
        All physical properties except the effective radius have been corrected for magnification effects.
    }%
}
\end{table*}

\subsection{Data Reduction}
\label{sec:reduction}
Our analysis combines two datasets: JWST NIRCam imaging and JWST NIRSpec/PRISM multi-object spectroscopy. For the imaging, we adopt the publicly available reduced mosaics and photometric catalogs released by the UNCOVER team \citep{Suess2024}.

For the spectroscopy, we retrieved the uncalibrated rate products (\texttt{*\_rate.fits}) directly from the Mikulski Archive for Space Telescopes (MAST), and processed them with the {\tt MSAEXP} pipeline \citep{msaexp}. The pipeline performs the subsequent spectroscopic calibration required for NIRSpec/MSA data, including WCS initialization, slit identification and WCS assignment, flat fielding, NIRSpec pathloss correction, and photometric calibration. The 2D spectra are then drizzled onto a common rectified grid. Our calibration use the JWST Science Calibration pipeline version with 1.16.0 and the {\tt MSAEXP} software version is 0.9.2. The Calibration Reference Data System (CRDS) context used for calibration is jwst$\_$1312.pmap.

A key advantage of {\tt MSAEXP} lies in its background subtraction strategy. Instead of relying solely on standard nodding subtraction, MSAEXP models and subtracts the background by fitting the source free regions of the 2D shutter. This approach offers two significant benefits: first, it maximizes the use of available information from the background pixels; second, by avoiding direct image subtraction, it preserves the 2D spatial structure of extended sources. This preservation is critical for our subsequent analysis of spatially resolved metallicity gradients.

% The proposal 9214 calibration used is also {\tt MSAEXP} and the method is medium resolution spectrum. The rdara are also use the uncalibrated rate products (\texttt{*\_rate.fits}) from the MAST and the pipeline is also 1.16.0  with the same version of 2561 reduction and the CRDS context is the same as.

% The reduction aslo follow the same as {\tt MSAEXP} software reduction and CRDS system. In the reduction of proposal 9214, the 

\subsection{Sample Selection and Emission Line Fitting}
\label{sec::emissionline}
Initial redshift estimates were drawn from the public UNCOVER redshift catalog \citep{Price2025}. We then refined the redshifts using the spectral fitting routine implemented in {\tt MSAEXP}, adopting the catalog redshifts as initial guesses and allowing a search window of $\Delta z = \pm 0.1$. We determined the spectroscopic redshifts using \texttt{MSAEXP} by fitting SED templates from \texttt{EAZY} \citep{eazy} to the observed spectra. At the best-fitting redshift, the spectra were refitted with a B-spline \citep{deBoor1978} continuum and nebular emission line templates to measure the emission line fluxes.

To build a robust sample for the analysis of high redshift galaxy evolution, we restrict our selection to sources at $7.5 < z < 10$. Within this redshift range, we further require simultaneous detections at $\mathrm{S/N} > 3$ in the three key emission features used in our metallicity diagnostics: \OII$\lambda\lambda3726,3729$, \OIII$\lambda\lambda4959,5007$, and \Hb. This selection ensures that all sources have the line ratios needed for robust gas-phase metallicity estimates via strong line methods.

\subsection{Spatially Resolved Spectral Extraction}
\label{sec::pixel}
To investigate the spatial variation of gas-phase metallicity, we require spatially resolved spectroscopy extracted at the pixel level. For each source, we extract independent 1D spectrum for every spatial pixel in cross dispersion direction. Each pixel level spectrum is then fit individually, following the procedure described in Section~\ref{sec::emissionline}, yielding spatially resolved emission line flux measurements that form the basis of our metallicity gradient analysis.

For each pixel level spectrum, we further require $\mathrm{S/N} > 3$ in the emission lines used for metallicity diagnostics, following the same criterion adopted for the integrated spectra in Section~\ref{sec::emissionline}, in order to ensure robust pixel metallicity inference.

\begin{figure*}
    \centering
    \includegraphics[width=1\linewidth]{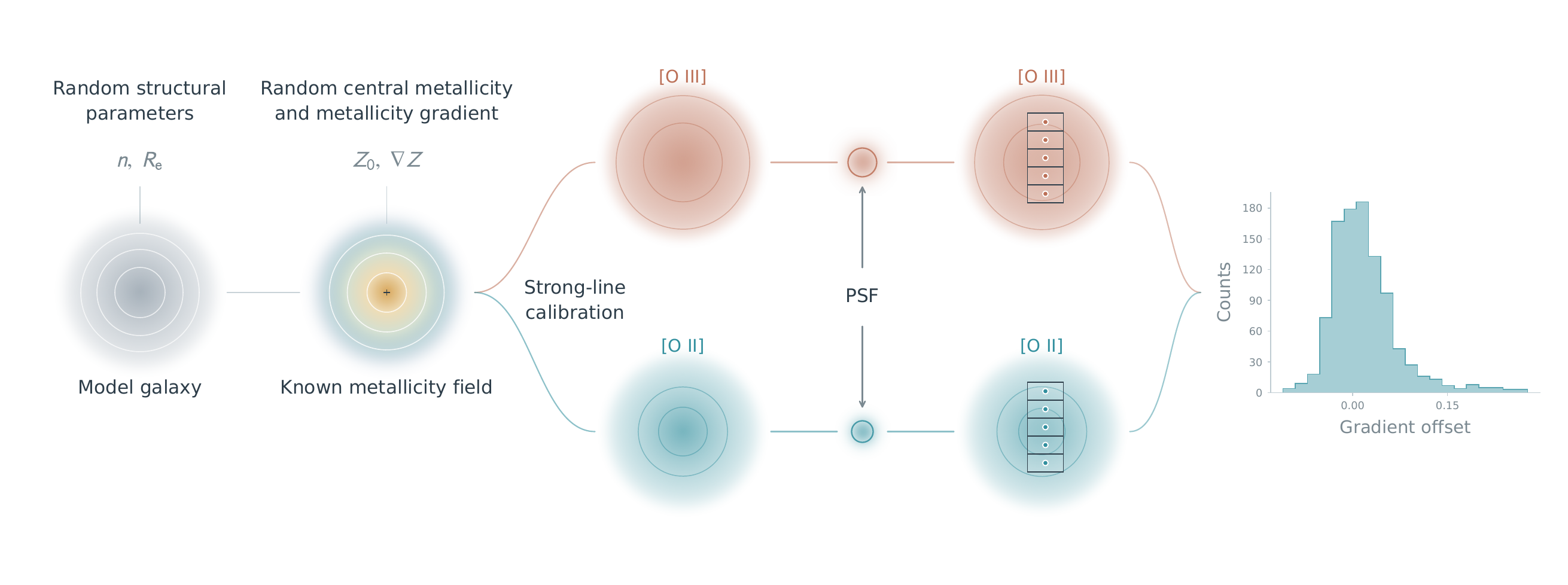}
    \caption{Schematic of the forward modeling used to assess PSF effects. Model galaxies with assigned metallicity distributions produce \OIII\ and \OII\ flux maps, followed by convolution with wavelength-matched NIRCam PSFs and NIRSpec spatial sampling. The final panel shows the distribution of offsets between recovered and intrinsic metallicity gradients.}
    \label{fig:psf}
\end{figure*}

\subsection{Instrumental Effects}
Instrumental effects can affect the extracted emission line fluxes, which may alter the emission line ratios measured in individual spatial pixels and consequently affect the inferred metallicity gradients. In this work, we perform forward modeling simulations to assess the impact of the point spread function (PSF) on our pixel-level metallicity measurements. The PSF can introduce flux mixing between adjacent spatial pixels, thereby modifying the measured emission line fluxes at the pixel level. This effect is expected to become more significant in JWST/NIRSpec observations at longer wavelengths \citep{Denneulin2023,zhou2026}.

To assess the impact of PSF flux mixing on our pixel level metallicity measurements, we perform a simple forward modeling simulation. We generate model galaxies with radially decreasing intrinsic metallicity profiles and vary the input metallicity gradient from $-0.38\,\mathrm{dex/kpc}$ to $-0.04\,\mathrm{dex/kpc}$. This range covers plausible negative metallicity gradients. In this simplified setup, we expect PSF smoothing to have similar effects on positive and negative gradients of equal magnitude. We therefore focus on negative gradients.

For each input metallicity gradient, we construct the corresponding two-dimensional metallicity distribution across the galaxy. Based on this metallicity field, we generate two-dimensional \OIII\ and \OII\ emission-line flux maps using the strong line calibration from \citet{bian2018}. Our sources span a redshift range of $z=7.6$--$9.3$. For each source redshift, we calculate the observed wavelengths of the \OIII\ and \OII\ emission lines and select the JWST/NIRCam filter with the closest pivot wavelength. Given the comparable PSF scales of JWST/NIRCam and JWST/NIRSpec at similar wavelengths, we adopt the empirical PSF FWHM of the selected NIRCam filter as an approximation to the corresponding NIRSpec PSF.

After PSF convolution, we resample the emission line maps to match the JWST/NIRSpec spatial sampling. To isolate the effects of PSF smearing, we consider only face-on galaxies in these simulations. We adopt a pixel scale of $0.1''$ along the cross dispersion direction and account for the $0.2''$ width of the NIRSpec MSA shutter along the dispersion direction by  integrating the maps over rectangular apertures of $0.1'' \times 0.2''$. We then recover the metallicity in each spatial pixel from the simulated \OIII/\OII\ line ratio and fit a linear radial profile to derive the observed metallicity gradient using five spatial pixels sampled within a single shutter. To explore the dependence of the PSF effect on galaxy structure and gradient strength, we repeat the simulation 1000 times while varying both the intrinsic metallicity gradient, over the range $-0.38\,\mathrm{dex/kpc}$ to $-0.04\,\mathrm{dex/kpc}$, and the Sérsic index. We then compare the recovered gradients with the input intrinsic gradients to quantify the systematic offset introduced by PSF flux mixing.

The parameter ranges adopted in our simulations are chosen to cover the parameter space of our galaxy sample. Since the impact of PSF smoothing depends on the structural properties of galaxies, such as the S\'ersic index and effective radius, we include realistic ranges of these parameters in our simulations. We adopt S\'ersic indices ranging from 0.7 to 2.0 and effective radii from $0.1''$ to $0.3''$, which are representative of our observed galaxies.

In addition, we consider the possible spatial offset between the NIRSpec shutter and the galaxy center. Since the shutter position may not be perfectly aligned with the intrinsic galaxy morphology in real observations, we introduce a random positional offset with a maximum value of $0.05''$ to account for this effect.

The resulting distributions of metallicity gradient offsets are approximately Gaussian, with standard deviations ranging from $0.050\,\mathrm{dex/kpc}$ to $0.056\,\mathrm{dex/kpc}$ across the redshift range considered. These values are significantly smaller than the statistical uncertainties of our measurements, indicating that PSF smoothing does not introduce a substantial bias into the inferred metallicity gradients. For an individual galaxy, applying a correction based on the mean simulated offset may introduce additional uncertainty and model dependence. We therefore do not apply an explicit PSF correction to the measured gradients. Instead, for each galaxy, we include the corresponding standard deviation of the simulated offsets as an additional systematic uncertainty in the total error budget, thereby accounting for the potential effects of the finite spatial resolution of the instrument. The complete workflow is illustrated in Figure ~\ref{fig:psf}.

\subsection{Metallicity and Dust Measurement}
\label{sec::metallicity}

The emission line fitting is carried out within the {\tt MSAEXP} framework described in Section~\ref{sec::emissionline}. Owing to the low spectral resolution of the PRISM data, intrinsic doublets cannot be resolved into their individual components and are instead modeled as single Gaussian profiles. For our sample at $z > 7.5$, the \Ha\ emission line is redshifted beyond the long wavelength cutoff of NIRSpec/PRISM ($\sim$5.3\,$\mu$m), so that the Balmer decrement \Ha/\Hb\ is unavailable as a dust diagnostic. We therefore adopt a joint Bayesian framework \citep{Wang2017} in which the gas-phase metallicity and dust attenuation are inferred simultaneously from the available emission lines, rather than correcting for dust as a separate pre-processing step.

Our methodology closely follows that of \citet{Wang2020,Wang2022}. The model emission line ratios as a function of $12 + \log(\mathrm{O/H})$ are taken from the strong line calibrations of \citet{bian2018}, which provide predictions for the ratios of \OIII$\lambda5007$, \NeIII$\lambda3869$, and \OII$\lambda\lambda3726,3729$ relative to \Hb. For each source, we construct a forward modeling method in which the predicted line fluxes using a \citet{Calzetti2000} attenuation curve, parameterized by $A_V$, scaled by an overall normalization $f_{\Hb}$ corresponding to the intrinsic \Hb\ flux, and then compared directly to the observed emission line fluxes.

The free parameters in the fit are therefore: the metallicity $12 + \log(\mathrm{O/H})$; the \Hb\ flux normalization factor $f_{\Hb}$; and the dust parameters $\sigma_V$ and $\theta_V$ in the non-centered parameterization $A_V = \mu_V + \sigma_V \theta_V$ \citep{neal2003slice,Betancourt2013}. Here, $\mu_V$ represents the mean of the prior distribution of $A_V$, $\sigma_V$ controls its dispersion, and $\theta_V$ is an auxiliary standard normal variate, $\theta_V \sim \mathcal{N}(0,1)$, independent of $\sigma_V$. Posterior sampling is performed with {\tt EMCEE} \citep{emcee}. We run 100 walkers for 3,000 steps each, discarding the first 1,000 steps as burn-in.

At each Markov Chain Monte Carlo (MCMC) step, $A_V$ is reconstructed from the sampled values of $\sigma_V$ and $\theta_V$. This reparameterization preserves the original Gaussian prior on $A_V$ while keeping the prior distribution of $\theta_V$ independent of $\sigma_V$. Consequently, even when $\sigma_V$ approaches zero, the prior width of $\theta_V$ remains constant, thereby mitigating the sampling difficulties associated with the narrow neck of Neal's funnel.

The likelihood takes the form:
\begin{equation}
\centering
L \propto \exp(-\frac{1}{2}\frac{(f_{\mathrm{EL}_{i}} - R_{i}f_{\mathrm{H}\beta})^2}{\sigma^2_{\mathrm{EL}_{i}} + f^2_{\Hb}\sigma^2_{R_{i}}} )     
\end{equation}
\label{eq::mcmc}

\noindent where $f_{\mathrm{EL}_{i}}$ and $\sigma_i$ are the observed flux and uncertainty of line $i$, $R_i$ is the model ratio of line $i$ to \Hb\ at specific metallicity from the \citet{bian2018} calibration.

In this regime, the dust attenuation must instead be constrained from the higher order Balmer decrement \Hg/\Hb. However, under Case~B recombination, \Hg\ is intrinsically weaker than \Hb\ by a factor of $\sim$2 and is therefore often weak in the fainter pixels of our sources. Directly inferring $A_V$ from \Hg/\Hb\ for each pixel would therefore lead to poorly constrained dust attenuation at large galactocentric radii, which would in turn propagate into substantial uncertainties in the recovered metallicity.

To address this, we adopt a two stage hierarchical approach. In the first stage, we measure the integrated galaxy \Hg/\Hb\ ratio, for which both lines are detected at high significance, and infer a global dust attenuation $\mu_V \equiv A_V^{\rm gal}$ under Case~B recombination at $T_{\mathrm{e}} = 10^4$\,K and $n_{\mathrm{e}} = 100$\,cm$^{-3}$. In the second stage, we run the pixel level metallicity MCMC, in which the local dust attenuation is allowed to deviate from the integrated galaxy value through a hierarchical prior centered on $\mu_V$, with the scatter controlled by the hyperparameter $\sigma_V$.

\begin{equation}
    A_V = \mu_V + \sigma_V \cdot \theta_V,
    \quad \theta_V \sim \mathcal{N}(0, 1),
\end{equation}

\noindent where $\mu_V$ is fixed at the first stage value, $\sigma_V$ controls the scale of the allowed deviation from $\mu_V$, and $\theta_V$ is a dimensionless standardized auxiliary variable sampled per pixel. The physical dust attenuation $A_V$ is reconstructed deterministically from $(\mu_V, \sigma_V, \theta_V)$ at each step of the chain. The total process are listed in Figure \ref{fig::mcmc_flow}.

% \usetikzlibrary{shapes.geometric, arrows.meta, positioning, calc}

\tikzset{
  box/.style    = {rectangle, rounded corners=4pt, draw, minimum width=5cm,
                   minimum height=1cm, align=center, font=\small},
  boxsm/.style  = {rectangle, rounded corners=4pt, draw, minimum width=3.2cm,
                   minimum height=1cm, align=center, font=\small},
  decision/.style = {box, fill=yellow!15},
  stage1/.style   = {box, fill=teal!15},
  stage2/.style   = {box, fill=blue!10},
  ncparam/.style  = {box, minimum width=8cm, fill=violet!12},
  output/.style   = {box, fill=green!12},
  special/.style  = {boxsm, fill=orange!15},
  arr/.style    = {-Stealth, thick},
  darr/.style   = {-Stealth, thick, dashed},
}

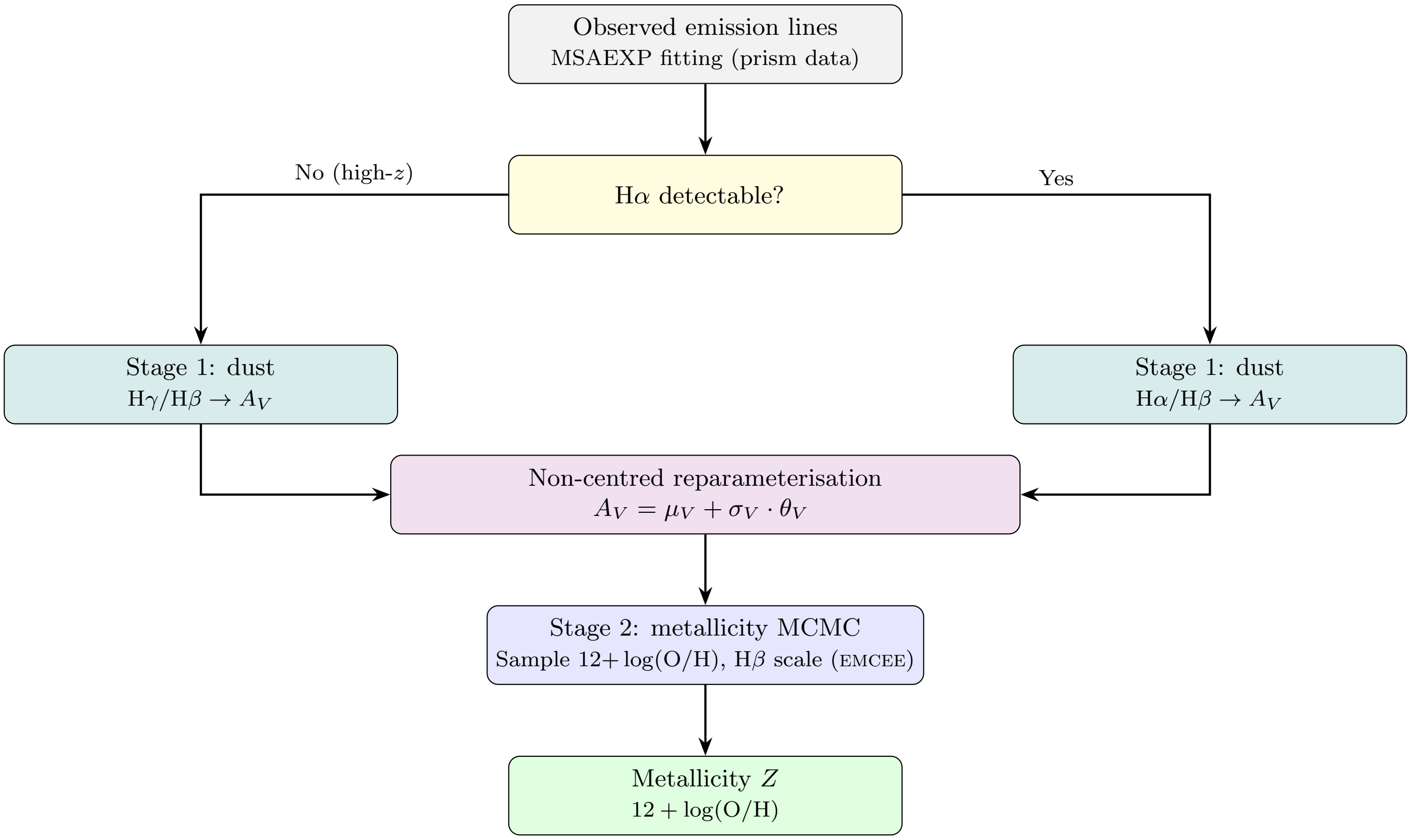
\begin{figure*}[htbp]
\centering
\begin{tikzpicture}[node distance=0.9cm and 1.8cm]

% Input
\node[box, fill=gray!10] (input)
  {Observed emission lines \\ \footnotesize MSAEXP fitting (prism data)};

% Branch decision
\node[decision, below=of input] (ha)
  {H$\alpha$ detectable? \footnotesize };

% Left branch: high-z, Hg/Hb
\node[stage1, below left=1.4cm and 1.4cm of ha] (dust_hg)
  {Stage 1: dust \\ \footnotesize H$\gamma$/H$\beta \to A_V$};

% Right branch: low-z, Balmer
\node[stage1, below right=1.4cm and 1.4cm of ha] (dust_ha)
  {Stage 1: dust \\ \footnotesize H$\alpha$/H$\beta \to A_V$};

% Non-centered reparameterization
\node[ncparam, below=2.8cm of ha] (ncp)
  {Non-centred reparameterisation \\
   $A_V = \mu_V + \sigma_V \cdot \theta_V$ \quad
   \footnotesize};

% Special case: Hg low S/N
% \node[special, below left=0.4cm and 1.5cm of ncp] (hg_sn)
%   {H$\gamma$ S/N low? \\ \footnotesize Use galaxy-int.\ $A_V$};

% Stage 2 metallicity
\node[stage2, below=of ncp] (mcmc)
  {Stage 2: metallicity MCMC \\ \footnotesize
   Sample $12{+}\log(\mathrm{O/H})$, H$\beta$ scale (\textsc{emcee})};

% Output
\node[output, below=of mcmc] (out)
  {Metallicity $Z$ \\ \footnotesize $12+\log(\mathrm{O/H})$};

% Arrows
\draw[arr] (input)   -- (ha);
\draw[arr] (ha)      -| node[above, pos=0.25]{\footnotesize No (high-$z$)}  (dust_hg);
\draw[arr] (ha)      -| node[above, pos=0.25]{\footnotesize Yes}            (dust_ha);
\draw[arr] (dust_hg) |- (ncp);
\draw[arr] (dust_ha) |- (ncp);
% \draw[darr] (ncp)    -- (hg_sn);
% \draw[darr] (hg_sn)  |- (mcmc);
\draw[arr]  (ncp)    -- (mcmc);
\draw[arr]  (mcmc)   -- (out);

\end{tikzpicture}
\caption{Two stage MCMC framework for inferring gas-phase metallicities. In Stage~1, the dust attenuation $A_V$ is inferred from the Balmer decrement when H$\alpha$ is available, or from the H$\gamma$/H$\beta$ ratio at higher redshift where H$\alpha$ falls outside the NIRSpec/PRISM wavelength coverage. The resulting galaxy level dust constraint is used as a prior in Stage~2, where pixel level metallicities are inferred with a non centred parameterisation to improve sampling efficiency and mitigate funnel like posterior geometries.}
\label{fig::mcmc_flow}
\end{figure*}

\section{Metallicity Gradient Measurements}
\label{sec::gradient}

Combining the pixel level spectral extraction described in Section~\ref{sec::pixel} with the metallicity inference framework of Section~\ref{sec::metallicity} yields a spatially resolved metallicity for each source. To convert these metallicities into radial metallicity gradients, each pixel must be assigned a physical galactocentric distance, which in turn requires that several geometric effects be properly accounted for. In this section we describe how the apparent pixel positions are corrected for gravitational lensing magnification and galaxy inclination before the gradient fit is performed.

\subsection{Magnification and Inclination Corrections}
\label{sec::geometry}
Because our targets lie behind the lensing cluster Abell\,2744, the apparent angular size of each source is magnified by gravitational lensing. We adopt the lensing models of \citet{Price2025} and \citet{Furtak2023}, which provide spatially resolved magnification maps in the Abell 2744 field. For each source we evaluate the local magnification factor $\mu$ at the position of the galaxy from the convergence $\kappa$ and shear $\gamma$ of the model. The five galaxies in our sample lie in regions of moderate magnification ($\mu \sim $ 2), where the local magnification gradient across the source is small and a single scalar correction is sufficient. Under this approximation, the intrinsic half light radius is recovered as

\begin{equation}
    R = R_e \,/\, \sqrt{\mu},
    \label{eq::mag_correction}
\end{equation}

\begin{figure*}
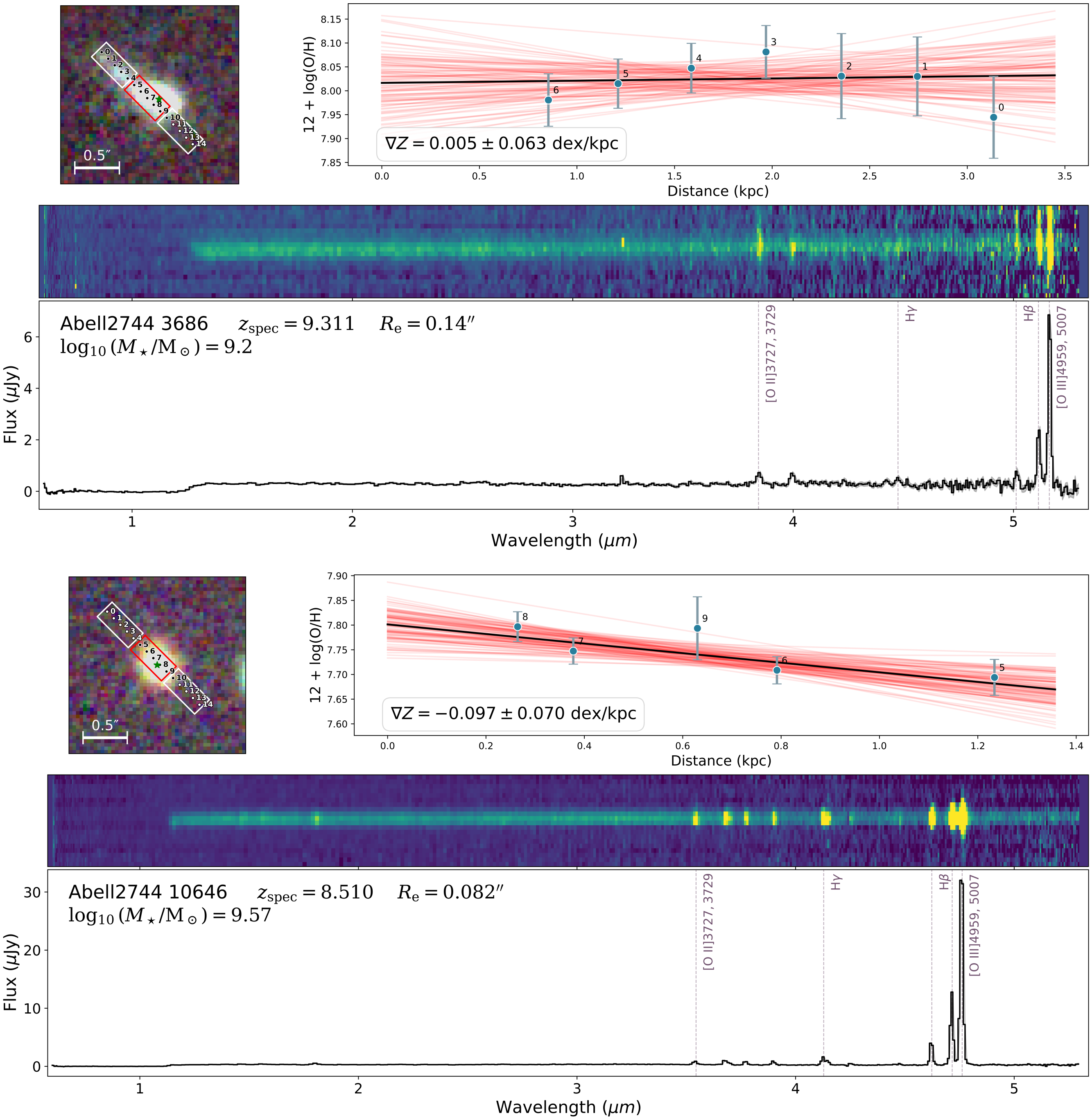

    \centering
    \includegraphics[width=0.99\linewidth]{3686_196_gradicent.png}
    \includegraphics[width=0.99\linewidth]{10646_178_gradicent.png}
    \caption{Two examples of galaxies with metallicity gradient measurements, together with their spectra and cutouts, are shown in the figure. The upper-left panel shows the cutout with the shutter footprint and pixel locations overlaid. The green star marks the galaxy center, and the white scale bar spans 0.5 arcsec. The upper-right panel shows the metallicity measurement for each pixel as a function of its galactocentric distance. The pixel numbers match those in the cutout. The black line marks the best-fit gradient, and the red lines show 100 realizations drawn from the multivariate normal distribution defined by the fit covariance matrix, visualizing the uncertainty of the fit. The bottom panel shows the corresponding two dimensional and one dimensional spectra, with the 1$\sigma$ flux uncertainty shaded in. The source ID, redshift, and stellar mass appear in the upper-left corner of the one-dimensional spectrum. }
    \label{fig:gradients_1}
\end{figure*}

where $R_e$ is the observed half light radius measured from the NIRCam imaging and $R$ is the intrinsic value used in our analysis. The same $1/\sqrt{\mu}$ factor is applied to the projected galactocentric distance of every pixel along the slit.

The observed projected size of each galaxy is also sensitive to its orientation with respect to the line of sight: an inclined disk appears foreshortened along its minor axis. To correct for this effect, we measure the morphological parameters of each source from the UNCOVER F444W imaging using {\tt GALFIT} \citep{galfit}, which provides the half light radius, position angle, and observed axis ratio $b/a$. Under the simplifying assumption that our sample galaxies are intrinsically circular thin disks, the inclination angle $i$ is recovered directly from the axis ratio as $\cos i = b/a.$ The projected galactocentric distance of each pixel is then corrected by deprojecting along the galaxy minor axis, converting the observed projected position in the sky frame into the intrinsic radial distance.

\begin{equation}
    r = \sqrt{x^{2} + (y / \cos i)^{2}},
    \label{eq::deproject}
\end{equation}

where $x$ and $y$ denote the projected distances along the major and minor axes of the galaxy, respectively, after rotating the coordinate system by the F444W position angle. The combination of Eq.~\ref{eq::mag_correction} and Eq. \ref{eq::deproject} yields the intrinsic galactocentric distance of each pixel, which we use in the subsequent gradient fits.

\subsection{Pixel Distance}
As described in Section~\ref{sec::pixel}, we extract an independent one dimensional spectrum for each spatial pixel in the two dimensional spectrum. To measure metallicity gradients, however, each spectral pixel must be assigned a physical galactocentric distance.

The key idea is to exploit the high angular resolution of JWST/NIRCam imaging to recover the spatial information that is otherwise collapsed along the cross dispersion direction within the MSA shutter. For each source, we place the physical shutter footprint enclosing the source onto the UNCOVER NIRCam mosaic and locate the sky position of each row in the extracted 2D spectrum along the cross dispersion axis.  In detail, we first anchor the central pixel to the shutter center, and then step outward along the cross dispersion direction in increments of the NIRSpec detector pixel scale ($0.1''$) to locate the remaining pixel centers.

For each pixel, we compute the projected distance to the galaxy center after applying the magnification and inclination corrections described in Section~\ref{sec::geometry}. This distance is taken as the physical galactocentric radius associated with the corresponding spectral pixel. Repeating this procedure for all pixels yields a pixel level mapping between cross dispersion position and intrinsic radial distance along the slit.

To further refine the spatial positions of the spectral pixels, we adopt the spectral trace solution provided by \texttt{msaexp}. For each source, \texttt{msaexp} fits the spatial profile of the two-dimensional spectrum to determine a cross-dispersion offset relative to the predicted spectral trace \citep{Heintz2025, Price2025}. We apply this offset to the predicted trace of each exposure and determine the position of each spatial pixel relative to the corrected trace. Using the JWST generalized world coordinate system (GWCS), we then transform the detector coordinates of each pixel center into sky coordinates at the observed wavelength of $\oiii\lambda5007$. For each spatial pixel, we adopt the median sky coordinates across exposures with valid sampling. We subsequently recalculate the physical galactocentric distances using the magnification and inclination corrections described in Section~\ref{sec::geometry}. The revised pixel positions and corresponding galactocentric distances are used throughout our metallicity gradient analysis and are reflected in the NIRCam image overlays and radial metallicity profiles presented in the corresponding figures.

\begin{figure}
    \centering
    \includegraphics[width=1\linewidth]{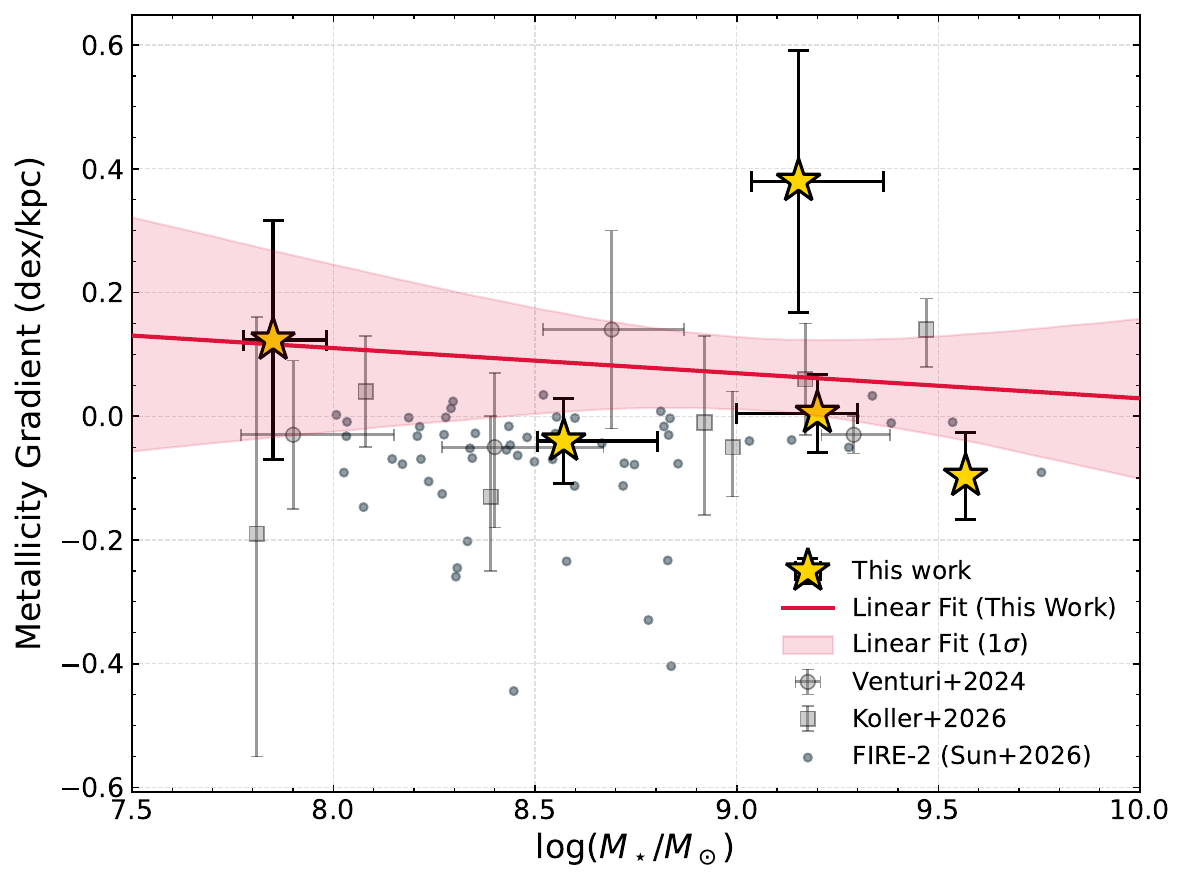}
    \caption{Stellar mass versus metallicity gradient. Our galaxies are shown as yellow stars. The red solid line shows the best-fit linear relation to our sample, with the red shaded region indicating the $1\sigma$ uncertainty. FIRE-2 simulated galaxies are shown as dark blue-grey points in the background \citep{sun2026}. Literature measurements from \citet{Koller2026} and \citet{venturi_gas-phase_2024} are shown as grey points.}
    \label{fig:stellarmass}
\end{figure}

\subsection{Star Formation Rate and Stellar Mass}
\label{sec::mass}
Star formation rates (SFRs) provide a key measure of the ongoing buildup of stellar mass in galaxies. Because \Ha\ falls outside the wavelength coverage of NIRSpec PRISM spectra at these redshifts, we adopt \Hb\ as the SFR tracer and convert it to \Ha\ assuming the Case~B recombination ratio $\mathrm{\Ha/\Hb} = 2.86$ ($T_{e} = 10^{4}$~K, $n_{e} = 10^{2}~\mathrm{cm^{-3}}$). To convert the intrinsic \Ha\ luminosity into SFR, we adopt the calibration of \citet{Reddy2018}, which is more appropriate for the low metallicities of high redshift galaxies:

\begin{equation}
    \mathrm{SFR}\,[\mathrm{M}_\odot/\mathrm{yr}] 
    = 3.236 \times 10^{-42}\,L(\mathrm{\Ha})\,[\mathrm{erg/s}]
    \label{eq:sfr}
\end{equation}

where the coefficient corresponds to a BC03 \citep{Bruzual2003} stellar population at $Z = 0.28\,Z_{\odot}$.

Stellar masses are derived from spectral energy distribution (SED) fitting using the \texttt{Prospector} code \citep{Prospector}. The photometry is drawn from the UNCOVER public catalogue \citep{Suess2024}, and is jointly fit with the JWST NIRSpec PRISM spectra reduced as described in Section~\ref{sec:reduction}. The resulting stellar mass and SFR are listed in Table~\ref{table:catalog}.

For Abell2744‑3686, the presence of a tidal tail makes the catalog photometry unreliable, and thus the stellar mass derived from the SED is not trustworthy. We therefore adopt the stellar mass from \citet{Boyett2024} for this galaxy, while retaining our own SFR measurements, as listed in Table~\ref{table:catalog}.

\begin{figure*}
    \centering
    \includegraphics[width=1\linewidth]{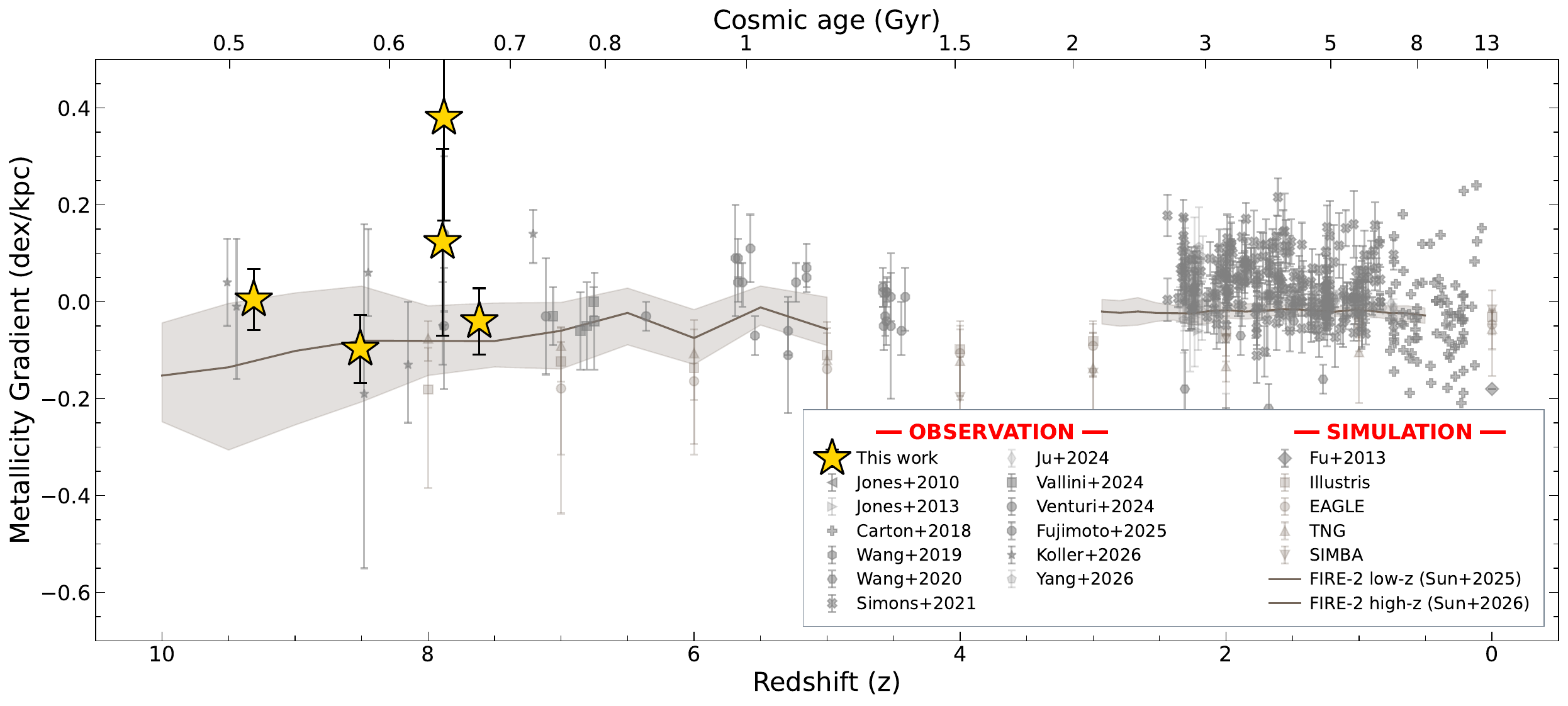}
    \caption{Metallicity gradient versus redshift. Our galaxies are shown as yellow points. Literature observational measurements are included for comparison and are compiled from \citet{vallini_spatially_2023}, \citet{carton2018}, \citet{Koller2026}, \citet{Jones2010}, \citet{Jones2013}, \citet{Wang2017}, \citet{Wang2019}, \citet{Wuyts2016}, \citet{Simons2021}, \citet{Wang2022}, \citet{Fujimoto2025}, \citet{RodrguezDel2024}, and \citet{venturi_gas-phase_2024}. Simulation results from \citet{Fu2013}, \citet{sun2026}, \citet{Sun2025} and \citet{garcia2025}. are also shown. The grey lines show the FIRE-2 predictions at low redshift \citep{Sun2025} and high redshift \citep{sun2026}, with the grey shaded regions indicating the 1$\sigma$ scatters.}
    \label{fig:metallicity_gradient}
\end{figure*}

\section{Discussion}

\subsection{Detailed Analysis of Individual Sources}
\label{discussion::sources}
Figure~\ref{fig:gradients_1} shows the NIRCam images, NIRSpec/PRISM spectra, and spatially resolved metallicity profiles of our sample (Section~\ref{sec::pixel}). Below, we discuss each galaxy’s metallicity gradient and its possible physical origin.

\textbf{Abell2744-3686}: This galaxy was first reported by \citet{Boyett2024}, and has since been the subject of several follow-up studies using medium-resolution NIRSpec spectra (GO-9214; \citealp{Chen2026,bik2026}), which reveal clear signatures of outflows and stellar winds, as well as evidence for shocks consistent with outflows \citep{wang2026emergingbaryoncyclegalaxy}. We measure an essentially flat metallicity gradient, which is plausibly the result of efficient mixing by the strong feedback driven outflows reported in these works.

\textbf{Abell2744-60157}: This source was previously studied by \citet{venturi_gas-phase_2024} with JWST/NIRSpec IFU observations, who reported a gradient of $0.14\ \mathrm{dex/kpc}$. Our analysis yields a somewhat steeper value of $0.38 \pm 0.21\ \mathrm{dex/kpc}$; despite the limited number of sampling points and potential instrumental effects in our study, the two measurements are consistent within their respective uncertainties. The residual difference is likely driven by differences in the metallicity calibration adopted and by the distinct spatial sampling of NIRSpec MSA versus IFU observations. Abell2744-60157 is a confirmed member of a proto-cluster at $z = 7.883$, suggesting that environmental interactions may also contribute to shaping its metallicity distribution. Similar environmental mechanisms have also been discussed in \citet{Yang_2026}. In addition, the steeper slope recovered here may partially reflect azimuthal asymmetries in the gas-phase metallicity, since the inferred gradient depends on the spatial direction sampled by the slit.

\textbf{Other sources}: The remaining three galaxies span the full range of observed gradient behaviours. Abell2744-8259 exhibits a flat gradient. Abell2744-10646 show negative gradients, while Abell2744-24531 displays a positive gradient.

Taken together, these results indicate that the spatially resolved metallicity distributions of high redshift galaxies cannot be attributed to a single mechanism. Negative gradients are consistent with the standard inside-out chemical evolution picture, whereas flat and positive gradients require additional processes such as mergers \citep{Duan2025}, pristine gas inflows \citep{Cresci2010, Almeida2014}, or strong feedback driven outflows \citep{Belfiore2017} that redistribute metals on galaxy scales.

\subsection{Metallicity Gradients versus Stellar Mass}

Previous simulations and observations suggest that gas-phase metallicity gradients can depend on stellar mass, although the strength and direction of this dependence vary with redshift and the adopted physical model \citep{Hemler2021,garcia2025}. At $5<z<9$, \citet{Li2025} report a tendency for metallicity gradients to become less negative with increasing stellar mass, while \citet{Koller2026} find tentative evidence for a similar trend toward more positive gradients at $z\sim 7-10$. A positive correlation between metallicity gradient and stellar mass is also predicted by the FIRE-2 simulations at $z\sim 5-10$ \citep{sun2026}. Motivated by these results, we investigate the dependence of metallicity gradients on stellar mass in our sample.

Figure~\ref{fig:stellarmass} shows the metallicity gradients of our five galaxies as a function of stellar mass, together with literature measurements in comparable redshift bins. Our sample spans approximately $7.5\lesssim\log(M_*/\mathrm{M}_\odot)\lesssim10.0$. A linear fit to the metallicity gradient as a function of $\log(M_*/\mathrm{M}_\odot)$ yields a slope of $-0.04\pm0.12$, which is consistent with zero. We therefore find no statistically significant evidence for a dependence on stellar mass within our sample. However, the small sample size and the uncertainty on the fitted slope limit our ability to constrain this relation.

The scatter in metallicity gradients may also depend on stellar mass. At $0.6<z<2.6$, \citet{Simons2021} find that the intrinsic scatter increases toward lower stellar masses, while \citet{sun2026} predict a broader distribution of gradients in lower-mass galaxies during the epoch of reionization. With only five galaxies, our sample does not allow us to robustly constrain the mass dependence of the intrinsic scatter. The observed dispersion may reflect both physical differences among galaxies and uncertainties in the gradient measurements.

As discussed in Section~\ref{discussion::sources}, the chemical structures of early galaxies may be shaped by localized metal enrichment, feedback-driven outflows, gas accretion, and mergers. Using the \textsc{SERRA} simulations at $z=7.7$, \citet{Pallottini2023} suggest that the relative contributions of radiative feedback, supernova feedback, and cosmological accretion and mergers to regulating star formation variability change with stellar mass. Although this result concerns star formation histories, it provides a physical context for interpreting the diversity of chemical structures in early galaxies. More directly, \citet{sun2026} show that localized star formation and the efficiency of metal mixing influence metallicity gradients in the FIRE-2 simulations. The limited sample currently available prevents us from distinguishing the relative contributions of these processes. Applying our method to larger samples of high-redshift galaxies could help constrain the dependence of metallicity gradients on stellar mass and clarify the processes governing early chemical evolution.

\subsection{Metallicity Gradients versus Redshift}
To investigate the possible evolution of gas-phase metallicity gradients with cosmic time, Figure~\ref{fig:metallicity_gradient} compares our measurements with literature results over $0 \lesssim z \lesssim 10$, including ground-based observations \citep{carton2018} and HST and JWST measurements \citep{Simons2021,Ju2025,Wang2022,Koller2026,Yang_2026}. This compilation places our five galaxies at $7.6 \lesssim z \lesssim 9.3$ in the broader context of galaxy chemical evolution.

The mean metallicity gradient of our sample is $0.07 \pm 0.06\,\mathrm{dex/kpc}$, close to zero. The literature measurements compiled here at $z>6$ yield a mean gradient of $-0.012\,\mathrm{dex/kpc}$. For comparison, \citet{carton2018} report a median gradient of $-0.039^{+0.007}_{-0.009}\,\mathrm{dex/kpc}$ for galaxies at $0.08<z<0.84$. Although the high redshift averages are closer to zero than this lower redshift median, this comparison alone does not establish a statistically significant evolution. In particular, a mean near zero can reflect a combination of positive and negative gradients, rather than uniformly flat metallicity profiles across the population. The diversity of gradients observed at similar redshifts by \citet{Koller2026} further highlights the importance of considering the full gradient distribution.

To assess whether galaxies at high redshift have flatter metallicity profiles than their counterparts at lower redshifts, we compare the gradient distributions in bins containing equal numbers of galaxies. We sort the observational sample presented in Figure~\ref{fig:metallicity_gradient} by decreasing redshift and construct successive bins of 22 galaxies, matching the number of objects available at $5.6<z<10$. This approach allows the distributions to be compared at a fixed sample size. For each bin, we calculate the median metallicity gradient and the scatter, defined as the standard deviation of the individual gradients.

The bin at the highest redshift, spanning $6 \lesssim z \lesssim 10$, has a median gradient of $-0.030\, \mathrm{dex/kpc}$ and a scatter of $0.12\,\mathrm{dex/kpc}$. In comparison, the scatter in the bins at lower redshifts ($z<6$) ranges from $0.034$ to $0.105\,\mathrm{dex/kpc}$, with similarly large dispersions found at $z\sim2$. However, in comparison with the median scatter across all low redshift bins (0.059 $\mathrm{dex/kpc}$), high redshift galaxies display an enhanced dispersion. This elevated scatter indicates that these early systems may be subject to more intense gas inflows and outflows.

\subsection{Comparison with Simulation Predictions}
Cosmological simulations provide a complementary perspective on the physical drivers of metallicity gradient evolution. Here we compare our measurements with predictions from four widely used simulation suites, including IllustrisTNG, EAGLE, FIRE-2, and SIMBA, which span a representative range of hydrodynamic schemes and feedback implementations.

Using the compilation of \citet{garcia2025} and results from \citet{sun2026}, we compare our measurements with predictions from modern cosmological simulations in the same stellar mass interval $10^{8}$--$10^{10}\,\mathrm{M}_\odot$.

These suites encompass large-volume simulations with relatively smooth feedback (IllustrisTNG, EAGLE, SIMBA). At high redshift, smooth-feedback models predominantly predict negative metallicity gradients \citep{garcia2025}. In contrast, bursty feedback in FIRE-2 drives more efficient radial metal mixing and yields flatter gradients on average \citep{garcia2026metallicitygradientsmoderncosmological}, although rapid central enrichment during the epoch of reionization can temporarily produce steep negative profiles \citep{sun2026}. For our stellar mass range, we adopt a representative FIRE-2 gradient of $\sim -0.064\,\mathrm{dex/kpc}$. Similarly, the remaining simulations yield gradients below -0.016 $\mathrm{dex/kpc}$ on average.

Our observed mean gradient of $+0.07\,\mathrm{dex/kpc}$ is flatter than these representative predictions. Although the offset is modest, it may indicate that the galaxies in our sample have experienced more efficient metal mixing than is captured by the average simulated population at similar stellar masses. Such enhanced mixing could be driven by frequent mergers or close-pair interactions, which are expected to be common at these redshifts and can redistribute enriched gas over galactic scales. Rapid accretion of metal-poor gas onto galaxy centres may also dilute central metallicities and produce flat or mildly inverted gradients. Alternatively, part of the difference may reflect observational effects, including PSF smoothing, the limited number of spatial resolution elements, and possible differences between the emission-line tracers used in observations and the gas-phase metallicity definitions adopted in simulations.

\section{Conclusion}

We present spatially resolved, pixel level gas-phase metallicity gradient measurements for five galaxies at $z = 7.6$--$9.3$ behind the Abell\,2744 cluster, drawn from the JWST UNCOVER NIRSpec/MSA PRISM survey. The radial sampling is reconstructed from the UNCOVER NIRCam imaging via a virtual mini-shutter scheme that maps each cross dispersion pixel onto a projected galactocentric distance, and the pixel metallicities are inferred with a two stage MCMC pipeline in which $A_V$ from the Balmer decrement is propagated into the metallicity sampling through a non-centred reparameterisation.

Our main results are as follows:
\begin{itemize}

\item We develop a pixel-by-pixel analysis framework that combines NIRSpec/MSA PRISM 2D spectra with NIRCam morphology to measure how gas-phase metallicity varies along each slitlet.

\item We find no clear correlation between stellar mass and metallicity gradient. The fitted slope
of $-0.04\pm0.12$ is consistent with zero, but the relation is not statistically significant for our five-galaxy sample. Our result therefore does not show the same clear mass-dependent trends reported by \citet{Koller2026} and \citet{Li2025}, and a larger sample is required to establish whether such a relation is present at these redshifts.

\item By binning the sample by redshift, we find that the high-redshift galaxies generally fall within the range of their low-redshift counterparts. However, they exhibit larger scatter, which may be attributed to more violent physical mechanisms at higher redshifts.

\item Compared with predictions from IllustrisTNG, EAGLE, SIMBA, and FIRE-2 at matched stellar mass \citep{garcia2025}, our observed mean gradient lies above all four simulation predictions.

\end{itemize}

This work demonstrates that the JWST NIRSpec/MSA PRISM, combined with high resolution NIRCam imaging, can deliver spatially resolved metallicity measurements well into the epoch of reionization. Application of this framework to more extensive MSA observations will allow the relations of metallicity gradient with stellar mass and redshift to be established on a statistically robust footing, providing a comprehensive sample for studying galaxy formation and evolution

% \section{References}\label{sec:8}

%%%%%%%%%%%%%%%%%%%%%%%%%%%%%%%%%%%%%%%%%%%%%%%%%%%%%%%
%%% Acknowledgements.
%%%%%%%%%%%%%%%%%%%%%%%%%%%%%%%%%%%%%%%%%%%%%%%%%%%%%%%
\begin{acknowledgments}
This work is supported by the National Natural Science Foundation of China (grant 12373009), the National Key R\&D Program of China No.2025YFF0510603, the CAS Project for Young Scientists in Basic Research Grant No. YSBR-062, the China Manned Space Program with grant no. CMS-CSST-2025-A06, and the Fundamental Research Funds for the Central Universities. XW acknowledges the support by the Xiaomi Young Talents Program, and the work carried out, in part, at the Swinburne University of Technology, sponsored by the ACAMAR visiting fellowship.
This work is based on observations made with the NASA/ESA/CSA
James Webb Space Telescope. The data were obtained from the
Mikulski Archive for Space Telescopes at the Space Telescope Science Institute, which is operated by the Association of Universities for Research in Astronomy, Inc., under NASA contract NAS 5-03127 for JWST.
\end{acknowledgments}

%%%%%%%%%%%%%%%%%%%%%%%%%%%%%%%%%%%%%%%%%%%%%%%%%%%%%%%
%%% Conflict of interest. 
%%%%%%%%%%%%%%%%%%%%%%%%%%%%%%%%%%%%%%%%%%%%%%%%%%%%%%%
% \begin{disclosure}
% \end{disclosure}

% \begin{thebibliography}{99}
% % 1. Introduction
% \bibitem{Arnouts05}
% Arnouts, S., Schiminovich, D., Ilbert, O., et al. 2005, ApJL, 619, L43, doi:10.1086/426733
% \end{thebibliography}

\bibliographystyle{aasjournalv7}
\bibliography{ref}

\end{document}